\documentclass[journal]{IEEEtran}

\usepackage[utf8]{inputenc}
\usepackage{amsmath,amssymb}
\usepackage{graphicx}
\graphicspath{{figures/}}
\usepackage{cite}
\usepackage{hyperref}
\hypersetup{colorlinks=true,linkcolor=blue,citecolor=blue,urlcolor=blue}

\begin{document}

\title{Precision, Memory and Read-Out Design for Measurement-Driven Photonic Optimization}

\author{Richard~Zhipeng~Wang, Panagiotis~S.~Karavelas, Jason~Sakellariou, James~S.~Cummins, Claudio~Conti, Pavlos~G.~Savvidis, and~Natalia~G.~Berloff%
\thanks{(Corresponding author: Natalia G. Berloff.)}%
\thanks{R. Z. Wang, J. S. Cummins and N. G. Berloff are with the Department of Applied Mathematics and Theoretical Physics, University of Cambridge, Wilberforce Road, Cambridge CB3 0WA, U.K. (e-mail of N. G. Berloff: N.G.Berloff@damtp.cam.ac.uk).}%
\thanks{P. S. Karavelas is with the Institute of Electronic Structure and Laser, FORTH, 70013 Heraklion, Crete, Greece.}%
\thanks{J. Sakellariou is with QUBITECH, Thessalias 8, GR 15231 Chalandri, Athens, Greece.}%
\thanks{C. Conti is with the Department of Physics, Sapienza University, 00185 Rome, Italy.}%
\thanks{P. G. Savvidis is with the Institute of Electronic Structure and Laser, FORTH, 70013 Heraklion, Crete, Greece, and with the Key Laboratory for Quantum Materials of Zhejiang Province, Department of Physics, School of Science, Westlake University, Hangzhou 310030, Zhejiang, China.}%
\thanks{This article has supplementary material provided by the authors.}}

\maketitle

\begin{abstract}
In measurement-driven photonic optimization, optical measurements supply energies and a computer decides how to change the configuration. We use the excluded-diagonals $N$-queens problem to study the cost of acquiring information that guides this decision. For a board one swap from a solution, weighting proposals by the energy decrease on removing individual queens increases the one-step solution probability by a factor proportional to $N$ (at fixed uniform mixing probability). The extra scalar measurements can outweigh this gain. In matched exact-value simulations at $N=20$ with 15 forbidden diagonals and $2^{20}$ acquisitions per run, retaining scalar measurements changes the informed-minus-uniform success difference from $-11.1$ to $+11.8$ percentage points. We propose a diagonal-resolved optical read-out that supplies the information needed to calculate both energy and removal scores in one acquisition. In an ideal projection geometry, the sufficient occupied-site photon budget for resolved detection is $\mathcal{O}(N^2\ln N)$, against a necessary $\Omega(N^3)$ for summed detection of the same signals near a solution. We derive precision bounds for integer recovery and show how retaining noisy measurements biases the stored energies. An $8\times8$ experiment demonstrates search with measured scalar energies, but not acceleration. The proposed parallel read-out is untested. Digital timings show why efficient local energy updates leave little scope for optical acceleration in this problem.

\end{abstract}


\noindent\textbf{Impact Statement:} An optical measurement speeds up a search only if the computation it saves or the improvement in the search outweighs its cost. Our simulations and experiments show that reusing scalar measurements can reverse the ranking of two search algorithms. Resolving the optical signals can also reduce the required photon budget in an ideal geometry. Digital timings put bounds on how long these measurements can take.

\section{Introduction}
\label{sec:intro}

\IEEEPARstart{A}{n} optical measurement can combine many contributions to an energy in parallel. In a spatial photonic Ising machine, binary variables are encoded on a spatial light modulator (SLM), and optical intensities give information about their energy \cite{pierangeli2019large,pierangeli2020adiabatic,pierangeli2021scalable,wang2024efficient,mohseni2022ising}. A computer, the \emph{controller}, proposes and accepts or rejects changes using these measurements. We call this \emph{measurement-driven optimization}, in contrast to machines whose optical or condensate dynamics perform the search \cite{mcmahon2016fully,inagaki2016coherent,pal2020rapid,parto2020realizing,berloff2017realizing,kalinin2020polaritonic,khosravi2025coherent}.

A fast measurement of the energy need not lead to a fast search. Amdahl's law bounds the speedup in terms of the fraction of digital work that the optics replace \cite{amdahl1967validity,meech2023data}. Measurement errors alter search decisions \cite{ceperley1999penalty,alquier2016noisy,pierangeli2020noise}; when readings are stored, those decisions also determine which errors persist, because a board whose reading is too low is more likely to be accepted and its reading is then kept. It matters, therefore, what is measured and what the controller retains.

We illustrate these issues with the excluded-diagonals $N$-queens problem \cite{gent2017complexity,torggler2019quantum}: place $N$ queens on an $N\times N$ board so that no two attack each other and none stands on a forbidden diagonal. Its energy, the number of violated constraints, is an integer, which allows exact recovery from sufficiently precise measurements, yet efficient digital updates make optical acceleration difficult. A search step exchanges the columns of two queens (a swap). We compare uniform search, which proposes random swaps, with informed search, which proposes swaps guided by local conflicts. After demonstrating search with scalar optical energies on an $8\times8$ board, we use simulations to separate the effects of measurement cost and noise. We then propose a parallel read-out of diagonal occupancies and derive its photon requirements. Finally, digital timings quantify the work available for optics to replace in $N$-queens and in dense Ising models.

In exact-value simulations at the largest tested acquisition budgets, informed search trails uniform search when every scalar energy is measured afresh; it leads in all four tested cases when the same steps are charged for a parallel read-out. The ranking thus depends on what is measured and what is retained, but these comparisons count acquisitions only: a digital $N$-queens step takes 4--28\,ns in our single-core implementation, which leaves little time for optical measurements, and we do not claim an optical speedup.

\section{The Benchmark: Excluded-Diagonals \texorpdfstring{$N$}{N}-Queens}
\label{sec:problem}

\subsection{Boards, Energy and Diagonal Occupancies}
\label{sec:exact_permutation}

The $N$-queens problem places $N$ queens on an $N\times N$ board with no two sharing a row, column or diagonal \cite{ball1960eight}. Here $D$ whole diagonals are forbidden, and their cells are \emph{blocked}; the set of blocked cells is the \emph{mask}. The NP-completeness results for more general variants \cite{gent2017complexity} do not establish the complexity of this restricted problem.

We impose one queen per row and column by representing a board as a permutation $\pi$ of $1,\ldots,N$, where $\pi(r)$ is the column of the queen in row $r$. Exchanging the columns assigned to two rows, a \emph{swap}, preserves these constraints \cite{zhang2009counting,sosic1991queens}, so a search by swaps has only diagonal conflicts and blocked cells to remove. Let $D_{r,c}$ be 1 for a blocked cell and 0 otherwise. Two cells share a diagonal exactly when they have equal $r+c$ or equal $r-c$, so the diagonal labels of cell $(r,c)$ are $d_+(r,c)=r+c$ and $d_-(r,c)=r-c$. The number of queens on diagonal $d$ of orientation $\sigma$ is
\begin{equation}
 \label{eq:diagonal_counts} n_d^{\sigma}(\pi)=\sum_{r=1}^{N}
 \mathbf{1}\{d_{\sigma}(r,\pi(r))=d\},\qquad \sigma\in\{+,-\},
\end{equation}
where $\mathbf{1}$ denotes the indicator function. A diagonal containing $n$ queens contributes $\binom{n}{2}$ conflicts. We define the energy as
\begin{align}
 H(\pi)&=P(\pi)+B(\pi),\label{eq:permutation_energy}\\
 P(\pi)&=\sum_{\sigma\in\{+,-\}}\sum_d
       \binom{n_d^{\sigma}(\pi)}{2},\nonumber\\
 B(\pi)&=\sum_{r=1}^{N}D_{r,\pi(r)}.\nonumber
\end{align}
Here $P$ counts attacking pairs, $d$ runs over the $2N-1$ diagonals of each orientation, and $B$ counts queens on blocked cells. The integer $H$ vanishes exactly at a solution.

\subsection{Removal Scores, Proposals and Acceptance}
\label{sec:removal_kernel}

The removal score of the queen in row $r$ is the decrease in energy on removing it:
\begin{equation}
 w_r(\pi)= n^+_{r+\pi(r)}-1+n^-_{r-\pi(r)}-1+D_{r,\pi(r)}.
 \label{eq:exact_removal}
\end{equation}
The score counts the conflicts involving that queen, plus one if its cell is blocked. Each attacking pair contributes to two scores and each blocked queen to one, so
\begin{equation}
 W(\pi):=\sum_r w_r(\pi)=2P(\pi)+B(\pi).
 \label{eq:score_sum}
\end{equation}
Thus $W=0$ precisely at a solution.

\begin{figure}[t]
\centering
\includegraphics[width=0.76\columnwidth]{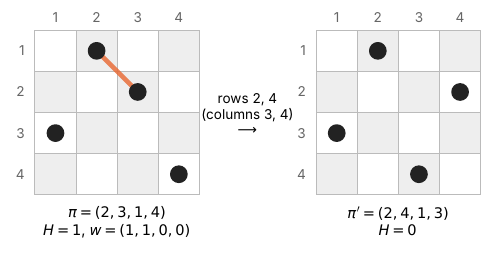}
\caption{An unblocked $4\times4$ board. Left: queens in rows 1 and 2 share the diagonal $r-c=-1$ (orange), giving $H=1$. Right: exchanging the columns of queens in rows 2 and 4 gives a solution.}
\label{fig:example}
\end{figure}

Figure~\ref{fig:example} illustrates why the removal score is useful but does not by itself determine a good swap. On the left board, the scores are $(w_1,\ldots,w_4)=(1,1,0,0)$. Swapping the queens in rows 2 and 4 gives a solution ($\Delta H=H(\pi')-H(\pi)=-1$), while swapping the two queens with positive scores, in rows 1 and 2, raises $H$ from 1 to 4. The solving swap pairs a queen in conflict (row 2, $w_2=1$) with one that is not (row 4, $w_4=0$). A proposal that drew both rows with probability proportional to their scores would never select row 4, and so would never propose this swap. This is why the informed proposal below draws only the first row by score and the second uniformly.

The \emph{uniform proposal} selects an unordered pair of rows uniformly at random. The \emph{informed proposal} \cite{zanella2020informed} mixes two ways of choosing a pair. With probability $\rho\in(0,1)$ it makes a uniform proposal. With probability $1-\rho$ it instead draws the first row with probability $w_r/W$ and the second uniformly from the remaining $N-1$ rows. With exact scores the search stops at a solution, where $W=0$, so the weights are used only when $W>0$. The probability of proposing the unordered pair $\{a,b\}$ is then
\begin{equation}
 q_{\pi}(a,b)=\frac{2\rho}{N(N-1)}+
 (1-\rho)\frac{w_a(\pi)+w_b(\pi)}{(N-1)W(\pi)}.
 \label{eq:full_support_proposal}
\end{equation}
The sum accounts for selecting either row first, and $\rho>0$ keeps every swap accessible. Conflict-directed proposals are used in the QS4 algorithm and in min-conflicts repair \cite{sosic1991queens,minton1992minimizing}; weighting by local scores is also familiar in stochastic search \cite{bortz1975new,balint2012choosing}.

The simulations accept a proposed swap with the Metropolis probability
\begin{equation}
 A_T(\Delta H)=\min\left\{1,e^{-\Delta H/T}\right\}.
 \label{eq:metropolis}
\end{equation}
Here the \emph{temperature} $T>0$ is a search parameter with units of energy. Downhill and neutral swaps are always accepted; uphill swaps are accepted with probability $e^{-\Delta H/T}$, which lets the search escape local minima. With informed proposals this rule need not sample the Boltzmann distribution; we use it for optimization only. Supplementary Eq.~(S3) gives the Hastings correction \cite{hastings1970monte}.

A one-step calculation shows how much the scores can help. Consider a board that is one swap from a solution, and let rows $a$ and $b$ be a swap that reaches it. Every violation must involve one of the two moved queens, and the two cannot share a diagonal, since swapping them would preserve that conflict. Each violation is therefore counted exactly once in $w_a+w_b$, so $w_a+w_b=H$. The swap lowers $H$ to zero and is always accepted, so it solves the board whenever it is proposed. We define the one-step gain $G_{\rm hit}$ as the probability that the informed proposal picks this swap divided by the probability that the uniform proposal picks it. The uniform probability is $2/[N(N-1)]$. Setting $w_a+w_b=H$ in Eq.~(\ref{eq:full_support_proposal}) and dividing by $2/[N(N-1)]$ gives
\begin{equation*}
 G_{\rm hit}=\rho+(1-\rho)\frac{NH}{2W}.
\end{equation*}
This value does not depend on which solving swap is chosen, because every solving swap has $w_a+w_b=H$. A board that more than one swap would solve therefore gets the same gain: the informed proposal's total chance of solving it in one step is $G_{\rm hit}$ times the uniform proposal's. Because $P,B\geq0$, $H=P+B$ and $W=2P+B$ satisfy $H\leq W\leq 2H$, so
\begin{equation*}
 \rho+(1-\rho)\frac N4\leq G_{\rm hit}\leq\rho+(1-\rho)\frac N2.
\end{equation*}
For $N=20$ and $\rho=0.05$, the informed proposal is therefore between 4.8 and 9.55 times as likely as the uniform one to solve the board in one step. Section~\ref{sec:digital_impl} shows that with fresh scalar readings an informed step costs $N+3$ acquisitions and a uniform step 2, a cost ratio of $(N+3)/2=11.5$ at $N=20$. Even the largest gain is below this ratio: one step from a solution, informed search with fresh scalar readings raises the chance of success by less than it raises the cost. The bound holds for a single step. It does not bound the solution time, since the two rules may visit different boards.

\subsection{Digital Implementation}
\label{sec:digital_impl}

A digital solver stores the $4N-2$ diagonal occupancies. A swap moves two queens, each leaving and entering two diagonals. It changes at most eight occupancies and requires four blocked-cell checks; its energy change and the updates cost $\mathcal O(1)$ operations (Supplementary Eq.~(S1)).

Our informed solver maintains individual scores in a Fenwick tree (a tree of partial sums), allowing weighted selection or a score update in $\mathcal O(\log N)$ operations. An accepted swap may change $\mathcal O(N)$ scores, because the scores of the unmoved queens on the affected diagonals change too; a rejected swap changes none. Alternatively, weights can be kept on diagonals rather than on queens. Since $2P=\sum_d n_d(n_d-1)$, with $d$ running over the diagonals of both orientations, the score sum is $W=\sum_d n_d(n_d-1)+B$. A row can then be drawn in two stages: first choose either a diagonal $d$, with probability $n_d(n_d-1)/W$, or the set of blocked queens, with probability $B/W$; then choose a queen uniformly from that set. The queen in row $r$ is chosen with probability $[(n^+_{r+\pi(r)}-1)+(n^-_{r-\pi(r)}-1)+D_{r,\pi(r)}]/W=w_r/W$, so this gives the same proposal. Because an accepted swap changes at most eight diagonal weights and $B$, this costs $\mathcal O(\log N)$ amortized operations per swap with $\mathcal O(N)$ auxiliary storage (Supplementary Sec.~S1). We did not time this alternative.

\section{What to Measure and What to Retain}
\label{sec:limits}

A \emph{read-out} is one calibrated optical acquisition, not necessarily one camera frame; a \emph{scalar} read-out returns a single energy. A \emph{removal board} is the current board with one queen taken out; the one for row $r$ has energy $H-w_r$. In a scalar informed step, one reading of the current board and $N$ \emph{removal readings}, one per removal board, give the scores by subtraction. Two further readings of the current and proposed boards give an independent acceptance difference. We call readings \emph{fresh} when nothing is stored and every value is measured anew at each step. With fresh readings, the uniform and informed steps therefore cost 2 and $N+3$ acquisitions, respectively. Averaging $M$ readings multiplies these costs by $M$.

Storing readings reduces these costs, and so does a \emph{parallel} read-out (Sec.~\ref{sec:occupancy}), which returns all diagonal occupancies, and hence the energy and every score, in one acquisition (Table~\ref{tab:policies}). Equal step counts test the quality of the proposals; equal acquisition budgets also count the cost of obtaining them. To assess elapsed time, we measure digital computation separately. Simulations stop at the first digitally verified solution or the prescribed limit; the experimental success criterion differs (Sec.~\ref{sec:experiment}).

\subsection{When Measurements Preserve the Search}
\label{sec:exact_decoding}

Consider an optical and an exact digital implementation of a search, started from the same state with the same random draws. \emph{Decoding} converts a measurement into a value used by the search (by rounding, for integers; Sec.~\ref{sec:integer_decoder}); it is \emph{correct} when it returns the exact value. Let $p_{\rm opt}(L)$ and $p_{\rm dig}(L)$ be their probabilities of reaching a verified solution within $L$ steps, and $\delta_L$ the probability that any decoded input affecting a decision (including fallback and stopping) is incorrect during those steps. Then
\begin{equation}
\label{eq:coupling_bound}
\left|p_{\rm opt}(L)-p_{\rm dig}(L)\right|\leq\delta_L.
\end{equation}
The coupling argument \cite{levin2017markov} requires no particular noise model. Let $E$ be the event that some decoded input affecting a decision is incorrect within the $L$ steps, so that $\Pr(E)=\delta_L$. Outside $E$, the two searches make identical decisions, so either both succeed or both fail. Hence $p_{\rm opt}(L)-p_{\rm dig}(L)=\Pr(\text{optical succeeds and }E)-\Pr(\text{digital succeeds and }E)$. Each term lies between 0 and $\delta_L$, which gives Eq.~(\ref{eq:coupling_bound}). It follows that, with correct decoding, any speedup must come from a shorter time per step. Decoding errors can raise or lower the optical success probability, so the bound is two-sided. Dividing by $p_{\rm dig}(L)$ gives $|p_{\rm opt}(L)/p_{\rm dig}(L)-1|\leq\delta_L/p_{\rm dig}(L)$, so the bound guarantees that the optical search succeeds about as often as the digital one only when $\delta_L\ll p_{\rm dig}(L)$.

\subsection{Time Available for Optical Measurements}
\label{sec:replaceable_work}

Let $t_{\rm dig}$ be the digital time per step and $t_{\rm ctl}$ the time for the controller to execute the same step when the required values are supplied at no acquisition cost, including the work of reading and using them. The net fraction of digital step time that could be saved is
\begin{equation}
\label{eq:oracle_fraction}
f=1-\frac{t_{\rm ctl}}{t_{\rm dig}}.
\end{equation}
We call $f$ the net replaceable fraction. It can be negative if supplied values cost more to use than to compute. With correct decoding, fixed step costs and negligible initialization, even instantaneous measurements leave the controller time $t_{\rm ctl}$ per step, so the speedup at equal target success is bounded by
\begin{equation}
\label{eq:amdahl}
\frac{T_{\rm dig}}{T_{\rm opt}}\leq\frac{t_{\rm dig}}{t_{\rm ctl}}=\frac{1}{1-f},
\end{equation}
where $T_{\rm dig}$ and $T_{\rm opt}$ are the times to reach that success probability. This is Amdahl's law \cite{amdahl1967validity}: with $f=0.5$ the speedup cannot exceed a factor of two. Supplementary Sec.~S3 treats a nonzero decoding-error probability.

If $k$ read-outs of duration $\tau_E$ per step (including programming, device response, recording and transfer) do not overlap with controller work, the optical step takes at least $t_{\rm ctl}+k\tau_E$, and acceleration requires
\begin{equation}
\label{eq:readout_budget}
k\,\tau_E<t_{\rm dig}-t_{\rm ctl}=f\,t_{\rm dig}.
\end{equation}
Additional processing must also fit within this time budget. Even a large $f$ therefore leaves little time when the digital step is short.

\subsection{Success Probability and Measurement Cost}
\label{sec:query_crossover}

Extra measurements are worthwhile only if they reduce the number of runs by enough to repay their cost. On a fixed instance, let two rules succeed with probabilities $p$ and $p_0$ within $L$ steps, costing $k$ and $k_0$ equal-duration read-outs per step. Since $R$ independent runs all fail with probability ${(1-p)^R}$, reaching a target success probability of at least $c$ takes $\lceil\ln(1-c)/\ln(1-p)\rceil$ runs of fixed length \cite{ronnow2014defining}, each costing $Lk$ read-outs. Neglecting integer rounding of the run count, the first rule uses fewer acquisitions if
\begin{equation}
\label{eq:readout_economy}
\frac{\ell(p)}{\ell(p_0)}>\frac{k}{k_0},\qquad \ell(p)=-\ln(1-p).
\end{equation}
We call $\ell(p)/\ell(p_0)$ the \emph{gain} of the first rule over the second. For rare successes, $\ell(p)\approx p$: doubling the cost of a step then requires roughly twice the success probability.

For fresh readings, the gain required of informed over uniform search is $(N+3)/2$ with scalar read-out and one with parallel read-out. Equation~(\ref{eq:readout_economy}) holds for a single instance. A gain computed from success probabilities averaged over instances, as in Fig.~\ref{fig:num_digital}(b), describes the ensemble.

\begin{table}[t]
\caption{Nominal read-outs for $K\geq1$ completed steps, without averaging or retries. $A$ counts accepted swaps among the first $K-1$ steps; no score is read after the last step.}
\label{tab:policies}
\centering
\footnotesize
\begin{tabular}{llcc}
\hline
Read-out & Controller stores & Uniform & Informed\\ \hline
Scalar & no reading (fresh) & $2K$ & $(N+3)K$\\
Scalar & energy & $1+K$ & $1+(N+1)K$\\
Scalar & energy and scores & $1+K$ & $1+K+N(1+A)$\\
Scalar & energy; digital scores & $1+K$ & $1+K$\\
Parallel & no reading (fresh) & $2K$ & $2K$\\
Parallel & occupancies & $1+K$ & $1+K$\\ \hline
\end{tabular}
\end{table}

With storage, a rejected swap leaves the current energy and scores unchanged; on acceptance the candidate reading becomes the current one. Neglecting initialization and the last step, refreshing all $N$ scores after acceptance costs about $1+aN$ acquisitions per informed step (one candidate energy, and $N$ removal readings after a fraction $a$ of the steps), where $a$ is the acceptance rate. Refreshing only the scores that the swap can change, those of queens on the diagonals it touches, costs about $1+a\bar k$, where $\bar k$ is their mean number after acceptance. The diagonal lists needed to identify them also allow exact digital updates (Supplementary Sec.~S6.5). What should be stored is the score, not the removal-board energy. A score depends only on the queen's own cell and the two diagonals through it, so a swap changes it only for queens on the diagonals the swap touches. A removal-board energy $H-w_r$ also contains the energy of the rest of the board, so it changes for every queen whenever $H$ changes. With stored scores, only queens on the affected diagonals need new removal readings; the other scores remain correct. Stored parallel occupancies or digitally maintained scores require only one new acquisition per step after initialization. With storage, the cost of a run depends on its own sequence of acceptances. Rather than substituting an average cost into Eq.~(\ref{eq:readout_economy}), we therefore count each run's acquisitions.

\section{Experimental Demonstration}
\label{sec:experiment}

\begin{figure*}[!t]
\centering
\includegraphics[width=0.88\textwidth]{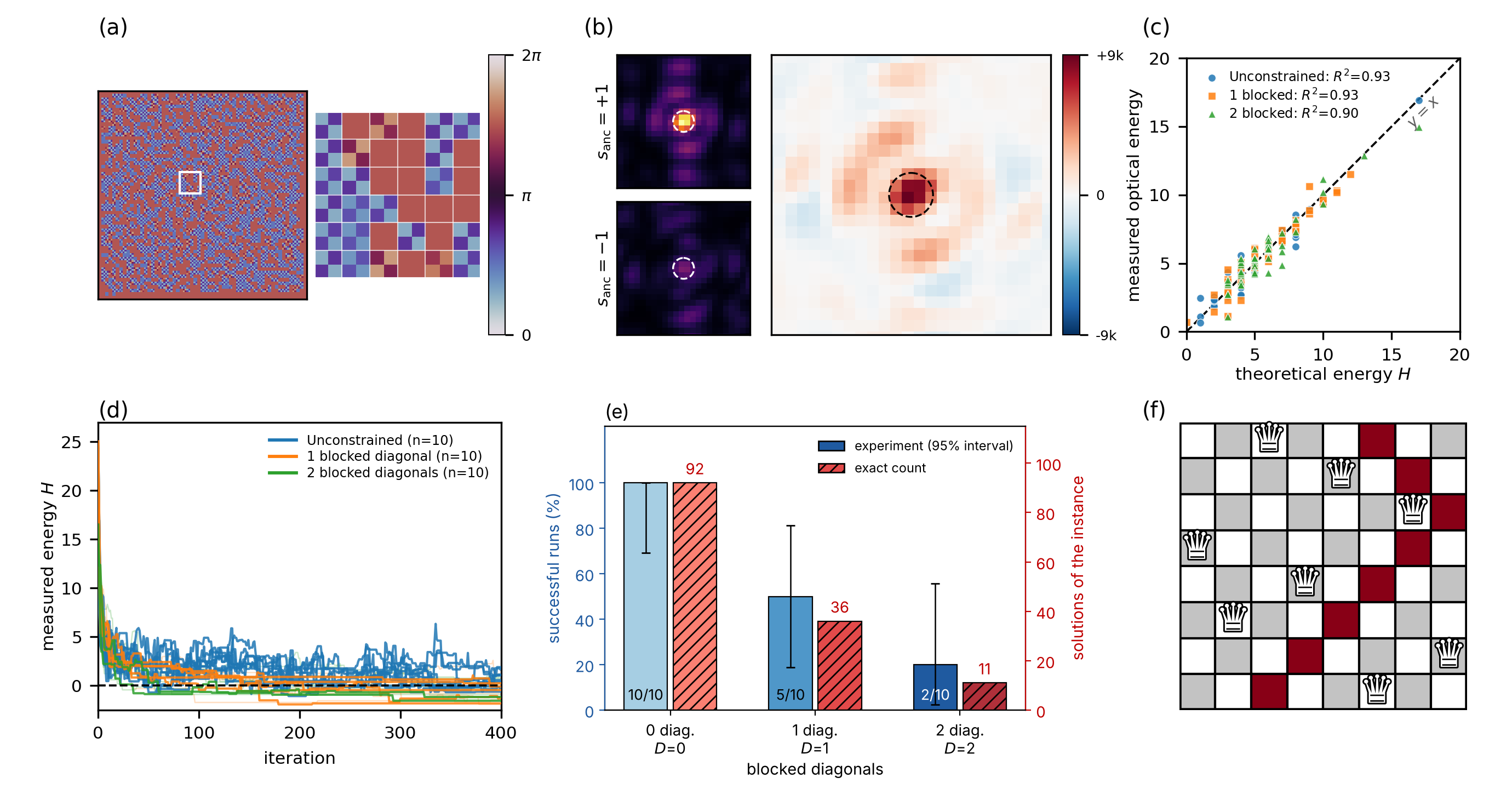}
\caption{Experimental optical demonstration on an $8\times8$ board. (a) SLM phase mask encoding the energy with spin-product macropixels ($59\times59$ macropixels of $16\times16$ SLM pixels). (b) Two-frame read-out: camera frames for ancilla spin $s_{\rm anc}=\pm1$ and their difference, integrated over a $3\times3$ window. Color scale in camera counts. (c) Calibrated readings against the energy of Eq.~(\ref{SPIM_Hamiltonian}); dashed line $y=x$. (d) Stored reading of the current board over the 400 steps (iterations) of each run; readings can be negative. (e) Left axis: percentage of successful runs for $D=0,1,2$ forbidden diagonals, with exact 95\% binomial intervals. The bars give counts out of ten. Right axis: exact number of solutions for each mask (see text). (f) A solution found for $D=2$; blocked cells in maroon.}
\label{Experimental_Figure}
\end{figure*}

We tested uniform search with measured scalar energies on an $8\times8$ board. Because the machine works with quadratic functions of binary variables, the board is described cell by cell. Let $x_i=1$ for an occupied cell and 0 otherwise, $A_{ij}=1$ for distinct cells sharing a row, column or diagonal and 0 otherwise, and $D_i=1$ for a blocked cell and 0 otherwise. The optical machine evaluates
\begin{equation} \label{SPIM_Hamiltonian}
    H = \frac{1}{2} \sum_{i, j} A_{ij} x_i x_j + \sum_{i} D_i x_i,
\end{equation}
where the factor $1/2$ counts each pair once. It reduces to Eq.~(\ref{eq:permutation_energy}) on permutation boards, which have no row or column conflicts. Supplementary Eq.~(S4) gives its spin representation.

The spin-product encoding \cite{sakellariou2025encoding} uses $s_i=2x_i-1$ and assigns an interaction, field or constant term to each SLM macropixel, a block of SLM pixels. A lens Fourier-transforms the modulated field. The camera integrates the intensity near zero spatial frequency, where the fields of all macropixels add. An intensity cannot be negative, whereas the energy contains terms of both signs. Subtracting two frames with an auxiliary spin $s_{\rm anc}=\pm1$ recovers the signed energy signal [Fig.~\ref{Experimental_Figure}(a,b)], so one read-out consists of two camera frames. After wavefront correction \cite{karavelas2026precisionhamiltonianencodingfullaperture}, a linear fit of the readings to the known energies gave $R^2=0.93,0.93,0.90$ for the three instances [Fig.~\ref{Experimental_Figure}(c)]. The setup is shown in Supplementary Fig.~S1. The encoding contains $\Theta(N^3)$ pair terms, of which $\Theta(N)$ change per swap; digital occupancy updates cost $\mathcal O(1)$ (Supplementary Sec.~S5). The time to prepare the phase mask was not measured.

Ten 400-step runs were made for each of three masks ($D=0,1,2$; 0, 5 and 8 blocked cells). The initial board had all queens on the main diagonal. Metropolis acceptance used a stored current-board reading and a new candidate reading. Instead of a fixed temperature, the experiment used a schedule in which the inverse temperature $\beta=1/T$ ran from 0.038 to 2.0, from 0.036 to 6.1 and from 0.033 to 4.1 for $D=0,1,2$, respectively. Unlike in the simulations, success was determined by digitally checking the lowest-reading board at the end of the run. There were 10, 5 and 2 successes (exact 95\% binomial intervals: 69--100\%, 19--81\% and 2.5--56\%). Enumeration gives 92 solutions without a mask, 36 for any five-cell diagonal, and 11 for the two diagonals shown in Fig.~\ref{Experimental_Figure}(f) (Supplementary Sec.~S2).

Because success was judged by the lowest-reading board, the reported success rates are conservative: a run counts as a success only when the board with the lowest reading is a verified solution, so a run that visited a solution but later read a nonsolution lower counts as a failure. The calibration in Fig.~\ref{Experimental_Figure}(c) compares readings with energies across boards, whereas the search uses differences between readings of successive low-energy boards. Repeated measurements of such boards, in the order the search visits them, would characterize the bias, variance and correlations of these differences directly. The modulator specifications \cite{hamamatsuX13138} suggest roughly $0.1$\,s per two-frame read-out. The experiment thus demonstrates that a Metropolis search whose acceptance decisions use only measured optical energies finds solutions of masked $8\times8$ instances.

\section{Measurement Precision and Memory}
\label{sec:scalar}
\label{sec:methods}

\subsection{Rounding Measured Integers}
\label{sec:integer_decoder}

Since energies and removal scores are integers, a sufficiently precise measurement recovers the exact value by rounding. A measured score $\widetilde w_i=w_i+e_i$ is decoded by rounding and, since true scores are nonnegative, clipping at zero:
\begin{equation}
 \check w_i=\max\left\{0,\left\lfloor\widetilde w_i+\frac12\right\rfloor\right\}.
 \label{eq:integer_score_decoder}
\end{equation}
This gives $w_i$ if $|e_i|<1/2$. The measured energy difference $\widehat\Delta$ of a swap is rounded without clipping: $\check\Delta=\lfloor\widehat\Delta+1/2\rfloor$. It gives the exact acceptance probability if $|\widehat\Delta-\Delta|<1/2$, where $\Delta=\Delta H$. This \emph{half-unit condition} applies to the error of the rounded quantity itself, not to each reading that enters it: errors of $+0.4$ and $-0.4$ in two readings give a difference with error $0.8$.

Suppose averaging $M$ independent repetitions gives a score error with systematic part bounded by $B_w$ and zero-mean Gaussian random part of variance at most $v_w/M$. Choose an error allowance $B_w<d_w<1/2$ and a failure probability $\zeta_w$ for the joint score recovery. The condition
\begin{equation}
 M\geq\frac{2v_w\ln(2N/\zeta_w)}{(d_w-B_w)^2}
 \label{eq:integer_score_budget}
\end{equation}
ensures all $N$ errors are within $d_w$ with probability at least $1-\zeta_w$, hence recovers the exact proposal for $W>0$. Averaging shrinks the random part of the error until it fits within $d_w-B_w$, and the logarithm arises because all $N$ scores must be recovered together. A union bound (Supplementary Sec.~S3) needs no independence across queens. Summing conditional failure bounds over scores, acceptance measurements and steps controls $\delta_L$ in Eq.~(\ref{eq:coupling_bound}).

Without rounding, negative estimates are clipped to zero and the clipped estimates replace the scores in the informed proposal. Let $\widehat q_\pi(a,b)$ be the resulting probability of proposing the pair $\{a,b\}$ from board $\pi$, and $q_\pi(a,b)$ the exact proposal of Eq.~(\ref{eq:full_support_proposal}). We measure their difference by the total variation distance $\|\widehat q_\pi-q_\pi\|_{\rm TV}=\tfrac12\sum_{\{a,b\}}|\widehat q_\pi(a,b)-q_\pi(a,b)|$, which is the largest change, over all sets of swaps, in the probability that the proposed swap lies in the set. If every score error is at most $\epsilon_w$ in magnitude and $N\epsilon_w<W$, so that the estimated total weight stays positive, then
\begin{equation}
\label{eq:noise_weight_tv}
\|\widehat q_{\pi}-q_{\pi}\|_{\rm TV}
\leq(1-\rho)\frac{N\epsilon_w}{W}
\end{equation}
(Supplementary Sec.~S3). Only the score-weighted part of the proposal, used with probability $1-\rho$, is affected, and $N\epsilon_w/W$ compares the largest total score error with the true total score. Because $W$ is small near a solution, small errors matter most there. For example, at $N=20$ with two queens of score 1 and eighteen of score 0, $W=2$; errors of 0.09 on the zero scores add 1.62 to the total weight, so the two conflicting queens are drawn with probability $2/3.62\approx0.55$ instead of 1. Keeping the distortion small therefore requires $\epsilon_w$ of order $W/N$, whereas correct rounding requires only errors below one half, independent of $N$.

Both the rounded and unrounded cases follow from Eq.~(\ref{eq:integer_score_budget}), whose derivation (Supplementary Sec.~S3) holds for any error allowance $d_w>B_w$, not only $d_w<1/2$. With rounding, $d_w$ is a fixed number below one half, so for unbiased errors ($B_w=0$) the sufficient number of repetitions per estimate grows only as $\mathcal O(\ln(N/\zeta_w))$. Without rounding, keeping the proposal error of Eq.~(\ref{eq:noise_weight_tv}) below a tolerance $\tau$ requires $d_w=\tau W/[(1-\rho)N]$, which for $W=\mathcal O(1)$ shrinks as $1/N$. Since $M$ scales as $1/d_w^2$, the sufficient number of repetitions grows as $\mathcal O(N^2\ln(N/\zeta_w))$. Rounding thus replaces an error allowance that shrinks with the board size by a fixed one. These bounds are sufficient, not optimal. Averaging cannot remove systematic errors. Rounding each energy before storage or subtraction is another option, with a run-level bound in Supplementary Sec.~S4; we did not simulate this decoder.

\subsection{Simulation Protocol}
\label{sec:protocol}

Scalar simulations use $Y=H(\pi)+\varepsilon$, with independent Gaussian read-out errors $\varepsilon\sim\mathcal N(0,\sigma_E^2)$ and $\sigma_E=0.25,0.5,1$ in energy units. These noise levels are illustrative; the errors of the experiment were not measured. A score or an acceptance difference is a difference of two readings, so its error has standard deviation $\sqrt2\sigma_E=0.35$, 0.71 and 1.41, to be compared with the tolerance of one half. For each energy estimate averaged over $M$ independent readings, $v_w=2\sigma_E^2$ in Eq.~(\ref{eq:integer_score_budget}).

U and I denote uniform and informed search ($\rho=0.05$), and R and Q denote raw and rounded values. For I, the two letters specify the score and acceptance-difference treatment, respectively; U has only the acceptance letter. Thus I-QQ rounds both quantities, I-RR rounds neither, and U-Q is uniform search with rounded acceptance differences. Negative estimates are clipped to zero; zero total weight triggers a uniform proposal. In the fresh protocol the scores share a current-board reading but the two acceptance readings are new.

We use 32 solvable test masks for each \emph{case} $(N,D)=(8,4),(8,6),(20,10),(20,15)$, with 32 fixed initial permutations per mask. Each test mask consists of the cells on $D$ distinct diagonals sampled uniformly from all $4N-2$ diagonals; only solvable masks are kept. The common temperatures (0.7 at $N=8$ and 0.15 at $N=20$) and primary budgets (up to $2^{15}$ and $2^{20}$ read-outs respectively) were fixed on separate validation masks. The two primary contrasts, I-QQ minus I-RR and I-QQ minus U-Q, average success differences at the largest budget equally over the twelve $(N,D,\sigma_E)$ conditions. The first tests whether rounding helps informed search, and the second whether informed search repays its extra acquisitions. Confidence intervals are obtained by resampling masks; each primary contrast has a 97.5\% interval, so that the pair has joint coverage of at least 95\% (Bonferroni correction). Supplementary Secs.~S6.1--S6.3 describe the protocol.

\subsection{Scalar Measurements: When Does Rounding Help?}
\label{sec:scalar_success}

Rounding is not necessarily helpful when measurement errors exceed half a unit. With fresh readings and $M=1$, rounding scores and differences reduced informed-search success by 2.7 percentage points (Bonferroni 97.5\% interval $-3.6$ to $-1.7$), largely because of the $(20,10)$ case at $\sigma_E=0.5$, where success fell by 27.9 points.

Rounding a measured difference between zero and one half to zero turns an uphill proposal into an always-accepted one. For a true unit increase at $T=0.15$, $\sigma_E=0.5$, the mean acceptance is 0.24 with rounding, 0.12 without rounding and $1.3\times10^{-3}$ for the exact difference (Supplementary Eq.~(S8)), so rounding admits many more uphill moves than the exact rule. Averaging improves precision, but costs more acquisitions. At $M=32$, $\sigma_E=1$ (an effective error of $\sigma_E/\sqrt M=0.18$ per energy estimate), with budgets 32 times the primary budgets ($2^{20}$ and $2^{25}$ at $N=8$ and 20), rounding helped informed search by 8.6 points; uniform search still led it by 9.3 points.

With fresh readings, I-QQ trailed U-Q by 5.6 points (97.5\% interval $-7.2$ to $-4.2$). Both primary contrasts remained negative after separate temperature tuning (each method at its own best temperature). Further variants and results appear in Supplementary Sec.~S6.3.

\begin{figure*}[!t]
\centering
\includegraphics[width=\textwidth]{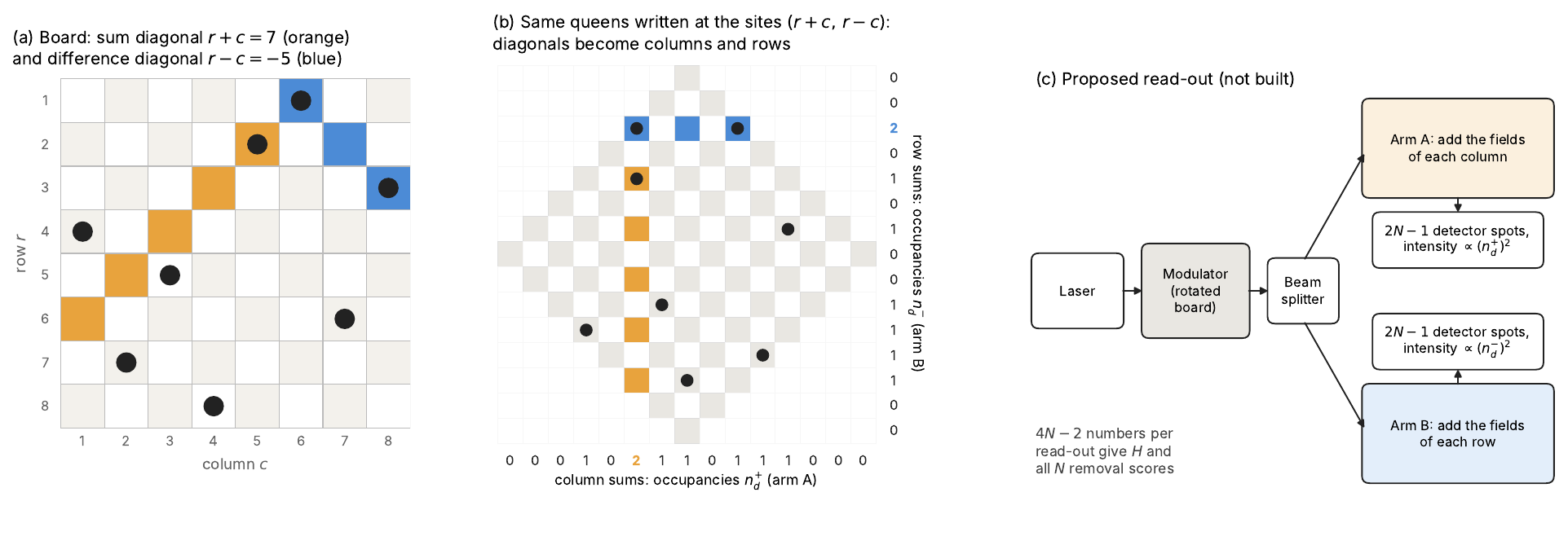}
\caption{Proposed read-out of diagonal occupancies (schematic; not built). (a) An $8\times8$ board with two pairs of queens that share a diagonal: the sum diagonal $r+c=7$ (orange) and the difference diagonal $r-c=-5$ (blue) each hold two queens. (b) The same board written at the sites $(r+c,\,r-c)$ of a square grid. The diagonals have become the columns and rows of the grid; the printed column and row sums are the occupancies. (c) Two-arm read-out: each arm adds the optical fields along one axis of the grid and detects $2N-1$ intensities.}
\label{fig:occupancy_readout}
\end{figure*}

\subsection{Retaining Measurements Changes the Noise Statistics}

Storing a reading reduces acquisition cost but changes its statistics. A candidate with a negative energy error is more likely to be accepted; its low reading persists until another swap is accepted. No such selection occurs when the current energy is measured afresh at every step.

The effect can be calculated in a simple case. For uniform Metropolis proposals at fixed $T$ without stopping, consider raw readings $H(\pi)+e$ with independent, board-independent fresh errors of density $g(e)$. Because the stored error is carried from step to step, the Markov state is the pair $(\pi,e)$, with stationary density proportional to $e^{-[H(\pi)+e]/T}g(e)$ if the normalizing integral is finite. The factor $e^{-e/T}$ favors negative stored errors. Integrating over $e$ leaves the Boltzmann board marginal unchanged (Supplementary Sec.~S4). For Gaussian fresh errors of zero mean and variance $\sigma_E^2$, the stationary stored error is Gaussian with mean $-\sigma_E^2/T$ and the same variance. A neutral swap, which exact energies always accept, then usually appears uphill, because its fresh reading is compared with a stored reading that is too low on average. Its acceptance probability at stationarity is $2\Phi(-\sigma_E/(\sqrt2 T))$, where $\Phi$ is the standard normal cumulative distribution function. At $T=0.15$, it falls from 0.239 to 0.0184 as $\sigma_E$ rises from 0.25 to 0.5. Low stored readings can therefore make it difficult to leave a board and can suppress scores calculated by subtraction, since a low current reading lowers every score formed from it. This equilibrium calculation does not directly describe stopped informed searches, rounded differences or drift. Board-dependent noise can change the stationary board distribution itself.

In the synthetic-noise runs, stored energies on nonsolution boards were biased downwards. Storage also reduces the acquisitions per step (Table~\ref{tab:policies}), so more steps fit in a budget. At the temperature tuned for fresh readings, storage raised success at equal budgets by 15.2 points for U-Q and 21.3 points for I-QQ, but reduced it by 5.2 points for U-R. With separately tuned temperatures, U-R gained 12.1 points. The stored I-QQ minus U-Q contrast was $+0.5$ points (97.5\% interval $-0.2$ to 1.3), which does not resolve an informed advantage; with separate tuning it was $+1.0$ points (0.3 to 1.7). Supplementary Sec.~S6.3 gives the remaining contrasts. These runs combine changes in acquisition cost, retained errors and acceptance rates. The exact-value comparison below isolates acquisition cost.

\section{Parallel Read-Out of Diagonal Occupancies}
\label{sec:occupancy}

With scalar read-outs, the scores of a board cost $N$ acquisitions beyond that of its energy. We propose measuring the diagonal occupancies together to obtain all scores from one acquisition. Torggler et al.\ proposed measuring column and diagonal occupancies to verify solutions in an atom--cavity solver \cite{torggler2019quantum}; here the same information guides swaps on an SLM-based machine.

\subsection{Optical Measurement of Diagonal Occupancies}

Each queen lies on one diagonal of each orientation, so the occupancies of each orientation sum to $N$. With $\binom n2=(n^2-n)/2$, Eq.~(\ref{eq:permutation_energy}) becomes
\begin{equation}
\label{eq:energy_from_occupancies}
H(\pi)=\frac12\sum_d\left[(n_d^{+})^2+(n_d^{-})^2\right]-N+B(\pi).
\end{equation}
The occupancies also determine the scores via Eq.~(\ref{eq:exact_removal}) given queen positions and the mask. Each occupancy is a sum of cell variables $x_i$, and the intensity of a sum of coherent optical fields is proportional to the squared modulus of that sum. Squared sums can be measured by focal-plane division \cite{veraldi2025fully} or other multiplexed optical methods \cite{yamashita2023low,shimomura2025parallel}.

\begin{figure*}[!t]
\centering
\includegraphics[width=\textwidth]{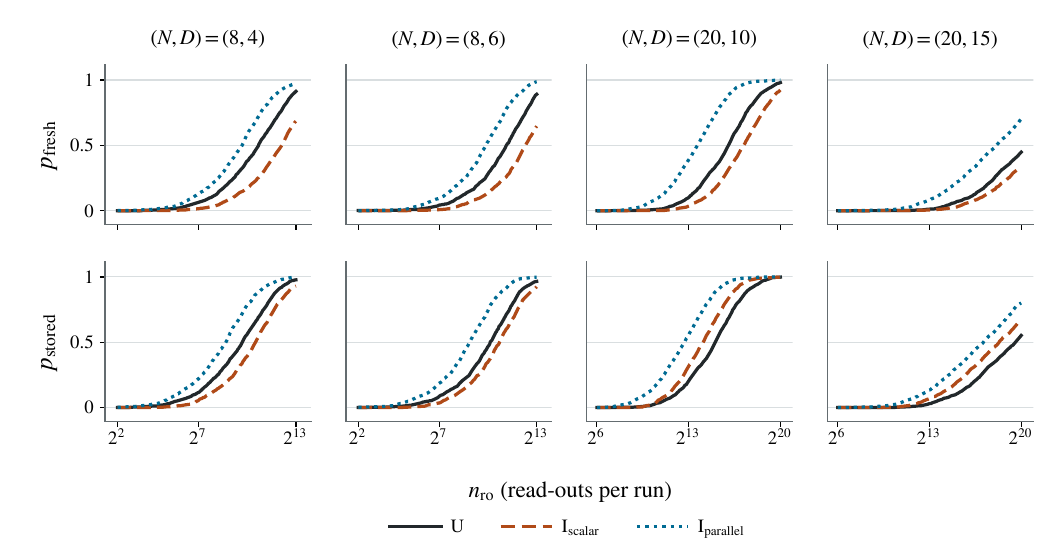}
\caption{Success probability ($p_{\rm fresh}$, top row, fresh readings; $p_{\rm stored}$, bottom row, stored readings) versus read-outs per run, $n_{\rm ro}$ (logarithmic scale), in exact-value simulations. Each column is one case $(N,D)$, and each panel averages 32 starts on each of 32 masks. U: uniform (either read-out); $\mathrm{I}_{\rm scalar}$: scalar informed, with all scores refreshed after an accepted swap if another step is taken; $\mathrm{I}_{\rm parallel}$: parallel informed. Costs follow Table~\ref{tab:policies}. The stored parallel curve also represents scalar energy with exact digital scores. $T=0.7$ ($N=8$) and 0.3 ($N=20$).}
\label{fig:matched}
\end{figure*}

In Fig.~\ref{fig:occupancy_readout}, the modulator maps cell $(r,c)$ to $(r+c,r-c)$, turning the diagonals $r+c=\text{const}$ into columns and the diagonals $r-c=\text{const}$ into rows. Occupied sites transmit equal coherent amplitudes and other sites are dark, requiring amplitude control or diffractive amplitude encoding on a phase-only SLM. In this idealization the $n$ equal fields of a diagonal add to a field proportional to $n$, so the intensity in its detector \emph{channel} is $\kappa n^2$, with $\kappa$ the calibrated single-queen intensity, including losses and beam splitting. The light is split into two arms, one for each diagonal orientation. In the first arm, anamorphic optics (for example, cylindrical lenses) image the field along the $r+c$ axis, so that each column of the grid stays at its own position, and Fourier-transform it along the $r-c$ axis. The zero-spatial-frequency component of a Fourier transform is the sum of the input fields, so a slit that passes only this line gives, at each position along it, the summed field of one column, that is, of one diagonal $r+c=\text{const}$. The second arm exchanges the two axes and gives the diagonals $r-c=\text{const}$. The two arms return $4N-2$ intensities, with range up to $\kappa N^2$. The controller decodes them and computes the energy and scores.

Separating the channels also lowers the photon requirement. For ideal Poisson detection, channel $d$ gives $X_d\sim\operatorname{Poisson}(\mu n_d^2)$ photoelectrons, where $\mu$ is the mean count from one queen. We compare two ways of detecting these signals. If all channels are summed on one detector, which yields only the energy, the mean total count is $2\mu(N+P)$, since $\sum_{\sigma,d}(n_d^\sigma)^2=2N+2P$; the blocked-cell energy is obtained digitally. A single attacking pair then adds $2\mu$ to a background of $2\mu N$, whose shot-noise fluctuations are of order $\sqrt{2\mu N}$. The increment exceeds the fluctuations only if $\mu$ is at least of order $N$: distinguishing equally likely $P=0$ and $P=1$ from the total count at fixed error below one half requires $\mu=\Omega(N)$. If instead each channel has its own detector, a diagonal with two queens has mean count $4\mu$, whereas under $P=0$ that channel has a mean of at most $\mu$, and the light from the other channels no longer adds to its noise. Maximum-likelihood decoding then recovers all occupancies with probability at least $1-\delta$ if
\[
 \mu\geq 2\ln\!\left(1+\frac{2(4N-2)}{\delta}\right).
\]
Resolved detection thus needs a single-queen count $\mu$ that grows only logarithmically with $N$, through the number of channels that must all be decoded, rather than linearly as for summed detection. In the ideal geometry, $\mu$ is smaller than the number of photons incident on the occupied sites by a factor of order $N^2$: the light is shared among $N$ queens, and projection onto the uniform mode of a line of $2N-1$ sites retains a fraction $1/(2N-1)$ of each queen's power. This factor gives a sufficient occupied-site input photon budget $\mathcal O(N^2\ln N)$ for resolved detection and a necessary $\Omega(N^3)$ for the specified summed-count test, at fixed confidence and efficiency (Supplementary Sec.~S5). Both bounds refer to the same ideal diagonal signals and do not apply to the experimental spin-product encoding. They omit detector, decoding and transfer costs; no power advantage has been measured.

\subsection{Matched Searches: Isolating Acquisition Cost}
\label{sec:occ_results}

Figure~\ref{fig:matched} isolates the cost of obtaining exact values: for each proposal rule the read-out and storage policies of Table~\ref{tab:policies} follow identical trajectories up to their budget limits, so their curves differ only through the acquisitions charged per step. This analysis was added after the primary synthetic-noise tests and was not specified in advance. Each case has 32 masks (different from the scalar study) and 32 starts per mask, with $T=0.7$ at $N=8$ and 0.3 at $N=20$. The largest budgets are $2^{13}$ and $2^{20}$ acquisitions. Supplementary Tables S1(c) and S2 give the full probabilities and paired mask-bootstrap intervals.

At the largest budget, fresh scalar informed search trails uniform search in the four cases $(8,4),(8,6),(20,10),(20,15)$ by 22.9, 24.4, 5.7 and 11.1 points. The same informed trajectories charged for parallel read-out lead by 6.0, 9.6, 2.0 and 25.2 points. All pointwise 95\% intervals exclude zero.

With stored readings and full score refresh, the mean scalar informed cost falls to roughly 3.5--3.6 acquisitions per step at $N=8$ and 2.3--2.5 at $N=20$. The larger board is cheaper per step because fewer of its swaps are accepted: the acceptance rates are near 0.3 at $N=8$ and 0.07 at $N=20$ (Supplementary Sec.~S6.5). At $(20,15)$ the informed-minus-uniform difference becomes $+11.8$ points (95\% interval 7.4--16.6), reversing the fresh-reading ranking. At $N=8$ informed scalar search still trails; at $(20,10)$ both nearly saturate at the largest budget, but at one quarter of it informed search leads by 5.4 points (2.1--9.4). Storage changes the value of guidance even without changing any individual search decision.

Stored parallel informed search leads uniform search by 24.9 points at $(20,15)$ and by 2.1 and 3.1 points in the two $N=8$ cases. Scalar informed search with exact digital scores and a stored energy gives the same trajectories and acquisition counts as stored parallel informed search, so the saving in acquisitions from the parallel read-out can be obtained equally by computing the scores digitally. The controller already stores the queen positions and could also compute the occupancies and the energy itself, in which case no acquisitions are needed at all. Fewer read-outs per run therefore show only that less is asked of the optics, not that the search runs faster: acceleration requires a read-out to take less time than the digital computation it replaces (Sec.~\ref{sec:replaceable_work}).

\begin{figure*}[!t]
\centering
\includegraphics[width=\textwidth]{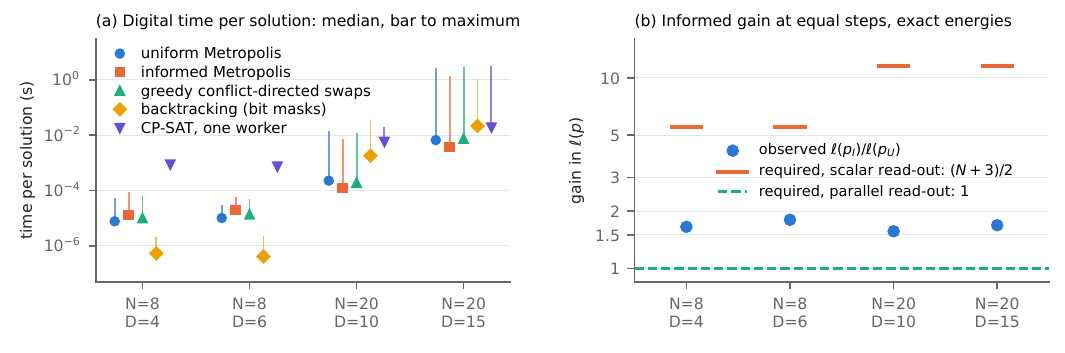}
\caption{Digital comparison on the 32 scalar-study test masks of each case. (a) Measured single-core time per solution of the digital solvers: median and bar to the maximum. The Metropolis solvers use temperatures tuned on validation masks. (b) Gain $\ell(p_I)/\ell(p_U)$, with $\ell(p)=-\ln(1-p)$ and $p_I$ and $p_U$ the success probabilities of informed and uniform proposals, at equal step counts and exact energies (2978 steps at $N=8$ and 45{,}590 at $N=20$; $T=0.7$ and 0.15), against the gains required with fresh readings: $(N+3)/2$ for the scalar read-out and one for the parallel read-out. CPU runtimes are measured; success probabilities are simulated.}
\label{fig:num_digital}
\end{figure*}

\subsection{Robustness to Channel Noise}

We also simulate independent Gaussian channel errors of standard deviation $\sigma_c$ around $\kappa(n_d^\sigma)^2$, with $\sigma_c/\kappa=0.1,0.25,0.5$ on the matched-study masks. Decoding chooses the nearest intensity level. When the controller identifies empty diagonals digitally from the queen positions and restricts the remaining counts to positive integers, errors smaller than $1.5\kappa$ suffice for correct decoding, because the nearest levels, $\kappa$ and $4\kappa$, are $3\kappa$ apart; without this information the tolerance is $0.5\kappa$, half the gap between 0 and $\kappa$. The controller checks that the decoded occupancies of each orientation sum to $N$ and repeats a failed acquisition, up to three acquisitions per board. This check cannot detect compensating errors. After three failures the last counts are used, with a uniform proposal if the current-board read-out failed. Supplementary Sec.~S6.4 gives the storage and budget rules.

Informed search leads uniform search by 10.7 points on average with fresh readings (95\% interval 8.7--12.7) and 7.6 with storage (5.6--9.7). For $\sigma_c\leq0.25\kappa$ and known empty diagonals, all fresh-reading decisions agree with exact-value runs over their common steps, although retries consume acquisitions. These Gaussian simulations test decoding only: they include no shot noise, power sharing or phase errors, and they do not compare the read-outs at equal optical power. The scalar and channel-noise studies use different masks, noise models and, at $N=20$, temperatures.

\section{When Can Photonics Accelerate Optimization?}
\label{sec:where}

An acquisition budget counts read-outs and takes no account of their duration. To assess elapsed time, we compare the acquisition requirements with efficient digital solvers, then measure the processor work that ideal read-outs could replace.

\begin{figure*}[!t]
\centering
\includegraphics[width=0.94\textwidth]{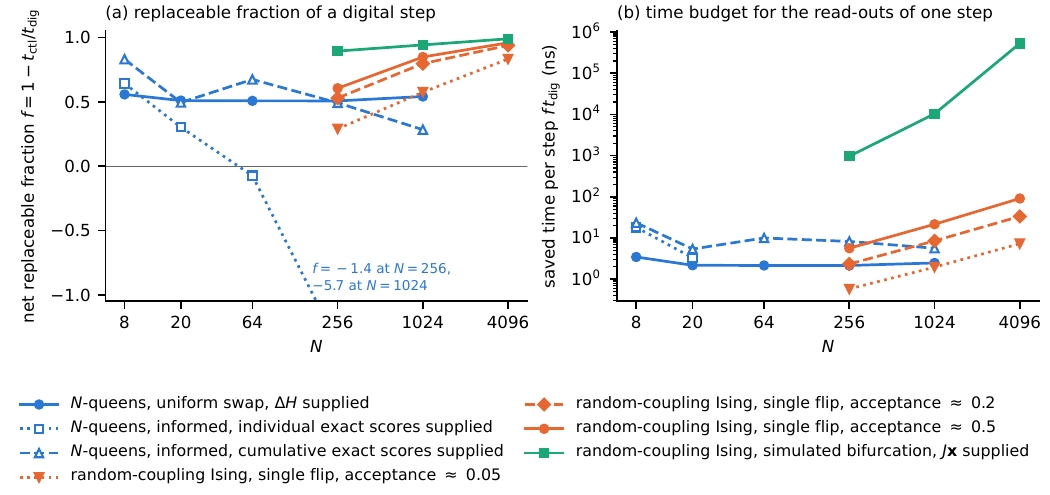}
\caption{Single-core digital timings from record-and-replay runs (Supplementary Sec.~S7); the supplied values were read from records held in the processor cache. (a) Net replaceable fraction $f$ of Eq.~(\ref{eq:oracle_fraction}). (b) Net saved time $f\,t_{\rm dig}$ per step, the budget for all read-outs of one step; negative values are omitted. Blue: $N$-queens, where $N$ is the board width. Orange: single-spin flips for Ising problems with random all-to-all couplings, with the energy change supplied, at temperatures chosen for the approximate acceptance rates shown. Green: ballistic simulated bifurcation for the same problems, with the product $J\mathbf x$ of Sec.~\ref{sec:ising} supplied. For the latter two, $N$ is the number of spins; equal horizontal coordinates do not represent comparable problems.}
\label{fig:oracle_fraction}
\end{figure*}

\subsection{Read-Out Times Required to Match Digital Solvers}
\label{sec:num_digital}

The \emph{break-even read-out duration} is the longest read-out time at which the search would match the digital time per solution. For each mask, we estimate it by multiplying the digital time per solution by the number of simulated successes divided by the total acquisitions, including unsuccessful runs. The estimate assumes zero controller cost. Masks with no successes contribute zero to the median over all 32 masks; if at least half have no successes, the median is reported as unresolved.

Figure~\ref{fig:num_digital}(a) compares single-core uniform and informed Metropolis search, greedy conflict-directed swaps \cite{sosic1991queens}, bit-mask backtracking and the constraint-programming solver CP-SAT \cite{ortools}. Metropolis temperatures were tuned for successes per unit time ($T=0.5$ at $N=8$, 0.3 at $N=20$). Runs of the first four solvers, which are C programs, were timed once each; CP-SAT timing excludes model construction (Supplementary Sec.~S7). Of the solvers tested, backtracking was fastest at $N=8$ (median 0.54 and 0.42\,$\mu$s for $D=4,6$); informed Metropolis was fastest at $N=20$ (0.13 and 3.8\,ms for $D=10,15$).

The largest median break-even durations for fresh scalar readings are 0.19\,ns at $N=8$ and 1.4\,ns at $N=20$; at $(20,15)$ and $\sigma_E=1$ the median is unresolved. For fresh parallel informed search with known empty diagonals and $\sigma_c\leq0.5\kappa$, the corresponding allowances are 0.22--0.51\,ns and 6.1--7.1\,ns. Storage with exact values roughly doubles the parallel allowances (Supplementary Table S3). These are requirements under optimistic assumptions; no optical read-out time was measured.

At equal steps with exact energies, the gain in $\ell(p)$ is 1.57--1.80 [Fig.~\ref{fig:num_digital}(b)], below the fresh scalar cost ratios $(N+3)/2$ of 5.5 and 11.5. Digital guidance can still help because the scores are updated without acquisitions.

\subsection{Time Saved in an \texorpdfstring{$N$}{N}-Queens Step}
\label{sec:timing}

An untimed run records the required energy differences, scores or matrix--vector products. We then time two runs with identical initial states and random draws: a digital run that computes these values ($t_{\rm dig}$ per step) and a replay that reads them from the record, held in processor cache ($t_{\rm ctl}$). The replay stands for an ideal read-out that delivers exact values at no cost. Both make the same decisions; the replay omits acquisition, decoding and score formation (Supplementary Sec.~S7). Their time difference $f t_{\rm dig}$ estimates the budget in Eq.~(\ref{eq:readout_budget}).

For uniform swaps at $20\leq N\leq1024$, supplying the energy change reduces the step time from 4.2--4.6\,ns to about 2.1\,ns, most of which is spent drawing random numbers, forming the proposal and deciding on acceptance. The saving of 2.2--2.5\,ns ($f=0.51$--0.54) must cover all optical work; at $N=8$ the corresponding times are 6.2 and 2.7\,ns ($f=0.56$). Even instantaneous read-outs would give at most a 2.0--2.3-fold speedup for this implementation. Two fresh acquisitions for $20\leq N\leq1024$ each have at most about 1.1--1.2\,ns, before further processing. Faster digital implementations \cite{isakov2015optimised} could reduce this allowance.

\subsection{The Cost of Using Supplied Scores}

Supplying the scores does not remove the work of selecting a move. The digital informed solver took 11--20\,ns per step for $20\leq N\leq1024$ (28\,ns at $N=8$). Replaying exact individual scores and scanning them to choose a queen takes $\mathcal O(N)$ operations: 7.6\,ns at $N=20$ but 134\,ns at $N=1024$. The replaceable fraction becomes negative at $N=64$ [Fig.~\ref{fig:oracle_fraction}(a)]. Scanning the supplied scores then takes longer than the digital solver needs to maintain and use its own; a negative $f$ does not mean that more information must slow a search.

If the running totals $S_i=\sum_{j\leq i}w_j$ are supplied instead, a binary search for the first $S_i>u$ with $u$ uniform on $[0,W)$ draws queen $i$ with probability $w_i/W$ in $\mathcal O(\log N)$ operations. Replay from cache gives $f=0.28$--0.83. Computing the running totals from individual scores costs $\mathcal O(N)$, however, unless they are directly available or maintained incrementally. Neither replay measures the cost of the proposed optical decoder.

\subsection{Ising Problems With All-to-All Couplings}
\label{sec:ising}

Despite its $\Theta(N^3)$ pair terms, the $N$-queens energy is cheap to update. A measurement can replace only the work of updating the quantities that a move changes, however many terms the energy has. For comparison we time Ising search with random symmetric all-to-all couplings $J_{ij}=\pm1$, energy $-\sum_{i<j}J_{ij}s_is_j$ and local fields $h_i=\sum_jJ_{ij}s_j$. A proposed flip costs $\mathcal O(1)$ using $\Delta E=2s_ih_i$, but acceptance requires $\mathcal O(N)$ field updates. Supplying $\Delta E$ for each step saves 0.6--91\,ns per proposal for $N=256$--4096 and acceptance rates near 0.05--0.5 [Fig.~\ref{fig:oracle_fraction}(b)]; the saving grows with the acceptance rate.

Ballistic simulated bifurcation \cite{goto2021high}, like analog iterative machines \cite{mourgias2023analog,kalinin2025analog}, updates continuous variables $x_i$, whose signs give the spins, using the full product $J\mathbf x$, which costs $\mathcal O(N^2)$ operations for dense couplings. Supplying this vector saves 0.97\,$\mu$s, 10\,$\mu$s and 0.53\,ms per step at $N=256,1024,4096$, respectively ($f=0.895,0.943,0.991$). These single-core timings suggest more scope for optics to replace digital work in dense problems \cite{mcmahon2023physics}. Since $J\mathbf x$ is generally noninteger, the half-unit condition does not apply to it.

\section{Conclusion}

The $N$-queens example shows why better proposals need not give a more efficient measurement-driven search. At the largest tested budgets, the cost of fresh scalar readings outweighed the informed-search gain in all four cases. Retaining readings reversed the ranking at $(20,15)$, and parallel read-out removed the extra acquisitions for score measurement. Storage also biases noisy readings and can reduce acceptance rates. In the proposed diagonal geometry, resolving channels has a more favorable photon-budget scaling than summing them, but the acquisition count can already be matched with digitally maintained scores.

Our experiment demonstrates scalar measurement-driven search but no acceleration. The digital benchmarks show why the work of updating an energy matters more than the number of terms it contains when assessing the time that optics could save. Dense Ising algorithms that repeatedly update many fields or compute matrix--vector products leave more scope for optical computation. The search experiments and success-probability simulations here are limited to $N\leq20$; larger sizes were used only for digital timings.

\section*{Acknowledgment}

The authors acknowledge support from the HORIZON EIC-2022-PATHFINDERCHALLENGES-01 HEISINGBERG Project 101114978. N.G.B.\ also acknowledges support from the Weizmann-UK Make Connection Grant 142568 and the EPSRC UK Multidisciplinary Centre for Neuromorphic Computing (grant UKRI982). N.G.B.\ and R.Z.W.\ used an AI assistant to help edit the manuscript and supplement, and check calculations and consistency.

\begin{IEEEbiographynophoto}{Richard Zhipeng Wang}
received an MMath and BA from the University of Cambridge (Cambridge, UK) in 2020, and a PhD in Applied Mathematics and Theoretical Physics from the University of Cambridge (Cambridge, UK) in 2025. He currently conducts research in the information technology industry. His research interests include physics-inspired computing, physics-based machine learning, and high performance computing. His ORCID is 0000-0001-7621-0416.
\end{IEEEbiographynophoto}

\begin{IEEEbiographynophoto}{Panagiotis S. Karavelas}
received the undergraduate degree in physics from the Department of Physics, University of Crete, Greece, in 2023, and the Master's degree in advanced physics from the same institute in 2024. He is currently a PhD student at the same institute. His research interests include optics, quantum optics, and optical computing.
\end{IEEEbiographynophoto}

\begin{IEEEbiographynophoto}{Jason Sakellariou}
earned his degree in Physics from the University of Crete in 2007, a Master of Science in Theoretical Physics of Complex Systems in 2008, and a Ph.D. in Statistical Physics from Universit\'e Paris Sud-11 in 2013. After postdoctoral positions in machine learning in Paris and at the Athena Research Center, Maroussi, Greece, he joined QUBITECH in October 2023 as a researcher and scientific programmer. His research interests include photonic computers and the software for controlling them.
\end{IEEEbiographynophoto}

\begin{IEEEbiographynophoto}{James S. Cummins}
received an MPhys in Theoretical Physics from the University of Manchester (Manchester, UK) in 2020 and a PhD in Applied Mathematics and Theoretical Physics from the University of Cambridge (Cambridge, UK) in 2025. He currently works in mathematical finance in industry. His research interests include optimization, algorithms, and computational finance. His ORCID ID is 0009-0002-0054-7148.
\end{IEEEbiographynophoto}

\begin{IEEEbiographynophoto}{Claudio Conti}
is Full Professor of Optics and of Nonlinear Waves at the Department of Physics of University Sapienza of Rome. He authored over 300 articles and the books \emph{Quantum Machine Learning} (2024) and \emph{Complex Photonics} (2026). His recent interests include merging concepts from complexity science, machine learning, photonics, and nonlinear optics for applications such as Ising machines and fundamental tests of quantum mechanics.
\end{IEEEbiographynophoto}

\begin{IEEEbiographynophoto}{Pavlos G. Savvidis}
received the B.Sc. degree in physics from the University of Athens, Athens, Greece, in 1998, and the Ph.D. degree in physics from the University of Southampton, Southampton, U.K., in 2001. He is currently a Professor at Westlake University, Hangzhou, China, where he leads the International Center for Polaritonics, and an Affiliated Researcher with the Institute of Electronic Structure and Laser, FORTH, Heraklion, Greece. His research interests include spatial photonic Ising machines for combinatorial optimization, exciton polariton condensates in semiconductor microcavities, and polaritonic quantum technologies.
\end{IEEEbiographynophoto}

\begin{IEEEbiographynophoto}{Natalia G. Berloff}
received the Ph.D. degree in mathematics from Florida State University, Tallahassee, FL, USA, in 1996. She is currently Professor of Applied Mathematics in the Department of Applied Mathematics and Theoretical Physics, University of Cambridge, Cambridge, U.K. Her research interests include physics-inspired computing, quantum fluids, and non-equilibrium condensates.
\end{IEEEbiographynophoto}

\end{document}